\documentclass[letterpaper]{article} 
\usepackage{aaai2027}  
\usepackage[hyphens]{url}  
\usepackage{graphicx} 
\usepackage{natbib}  
\usepackage{caption} 
\usepackage{algorithm}
\usepackage{algorithmic}
\usepackage{pifont}
\usepackage{amsmath} 
\usepackage{multirow} 
\usepackage{amssymb}
\usepackage{makecell}
\usepackage[table]{xcolor}

\usepackage{newfloat}
\usepackage{listings}
\DeclareCaptionStyle{ruled}{labelfont=normalfont,labelsep=colon,strut=off} 
\floatstyle{ruled}
\newfloat{listing}{tb}{lst}{}
\floatname{listing}{Listing}

\usepackage{booktabs}
\usepackage[most]{tcolorbox}

\newtcbtheorem[auto counter, number within = section]{cmt}{}{
	colbacktitle = black!70!white, colframe = black!70!white,
	colback = black!5!white,
	fonttitle=\bfseries,
}{t}

\makeatletter
\newcommand{\appendixheader}{
  \twocolumn[%
    \begin{center}
      {\Large \bfseries Technical Appendix\par}%
    \end{center}
    \vspace{1em}%
  ]
}
\makeatother

\title{ShiftShield: Detecting Jailbreak Attacks against Large Vision-Language Models via Monitoring Perception-to-Decision Safety Dynamics}
\author{
    Hongyi Li\textsuperscript{\rm 1}, 
    Chu Wang\textsuperscript{\rm 1}, 
    Yang Yang\textsuperscript{\rm 2}, 
    Chengxuan Zhou\textsuperscript{\rm 1}, 
    Yufei Wang\textsuperscript{\rm 1}, 
    Xinrui Yang\textsuperscript{\rm 1}, \\
    Jiawei Ye\textsuperscript{\rm 1}, Jie Wu\textsuperscript{\rm 1}\corresponding
}
\affiliations{
    \textsuperscript{\rm 1}
    College of Computer Science and Artificial Intelligence, Fudan University \\
    \textsuperscript{\rm 2}
    China UnionPay Co., Ltd \\
    \{hongyili22, chuwang24, cxzhou24, yufeiwang25, yangxr25\}@m.fudan.edu.cn;
    yangyang3@unionpay.com;\\ 
    \{jwye, jwu\}@fudan.edu.cn
}

\begin{document}

\maketitle

\begin{abstract}
Large Vision-Language Models (LVLMs) are vulnerable to evolving jailbreak attacks, which bypass their safety alignment and pose significant security threats. Existing defenses primarily modify the target model or perform inference-time detection, but their limited understanding of how jailbreak attacks disrupt LVLMs’ internal safety mechanisms hinders generalization to emerging attacks. To bridge this gap, we investigate why LVLMs comply with jailbreak inputs while rejecting their original harmful counterparts by characterizing their internal safety dynamics from perception to decision. Our analysis reveals that original harmful inputs progress from distributed to global risk, followed by component-wise and ultimately layer-wise refusal tendencies, whereas jailbreak inputs weaken one or more stages and shift the final decision toward affirmation.
Motivated by these findings, we propose ShiftShield, a novel jailbreak detection method that monitors stage-specific and cross-stage shifts in perception-to-decision safety dynamics using safety features from informative layers and components.
Extensive experiments demonstrate that ShiftShield achieves strong detection performance across diverse jailbreak attacks, reducing average attack success rates by 18.8–36.9 percentage points while preserving benign utility and maintaining efficiency.
\end{abstract}


\section{Introduction}
Large Vision-Language Models (LVLMs) have demonstrated remarkable capabilities in jointly understanding textual and visual inputs, achieving strong performance across diverse multimodal tasks~\cite{1-bai2025qwen3}.
However, these capabilities also expose new safety vulnerabilities~\cite{4-luo2024jailbreakv28k}. 
In particular, LVLM jailbreak attacks use text-based methods~\cite{5-li2025jailpo} and multimodal strategies~\cite{8-hao2026activation,11-jeong2025playing} to circumvent model safeguards and induce harmful outputs.
Recent evaluations confirm that these attacks remain effective even against robustly aligned models~\cite{14-jia2025omnisafebench}, threatening the safe use of LVLMs.

Existing defenses against these jailbreaks generally rely on model-level mitigation~\cite{23-jiang2025safemllm} or inference-time detection~\cite{24-hua-etal-2026-rethinking,26-GuardReasoner-VL}.
Model-level mitigation strengthens refusal against harmful inputs through safety fine-tuning~\cite{17-liu2024safety} or internal interventions~\cite{15-zeng2026safesteer}, often requiring substantial resources and potentially impairing benign utility.
By contrast, without modifying the target model, inference-time detection identifies harmful inputs through guard models~\cite{20-helff2024llavaguard}, multiple inferences~\cite{21-lee2025qguard}, or internal representation signals~\cite{22-jiang2025hiddendetect}.
Despite recent progress, these defenses are often tailored to specific attack patterns and focus mainly on observable jailbreak outcomes rather than how jailbreaks alter LVLMs’ internal safety mechanisms.
This limited understanding of the underlying failure process hinders their generalization to evolving attacks.

To bridge this gap, we investigate a fundamental question: Why do LVLMs comply with jailbreak inputs while rejecting their original harmful counterparts?
Drawing on activation-based~\cite{28-zhang2025jbshield} and circuit-based~\cite{29-he2026jailbreakscope} interpretability, we analyze LVLMs' internal safety dynamics across benign, original harmful and jailbreak inputs.
Specifically, we construct a shared risk direction to identify harmful semantics across modality configurations. 
Using this direction, we characterize the internal safety dynamics from perception to decision using distributed and global risk scores, together with decision tendencies across layers and components.
Our analysis reveals that original harmful inputs progress from distributed to global risk, followed by component-wise and ultimately layer-wise refusal tendencies.
In contrast, jailbreak inputs weaken one or more stages of this process, shifting responses toward affirmation.

Based on these insights, we propose ShiftShield, a novel jailbreak detection method that monitors shifts in perception-to-decision safety dynamics.
Guided by this stage-wise progression, ShiftShield derives safety features from informative layers and components.
To capture attack-dependent variations, ShiftShield combines a local detector for salient stage-specific shifts with a joint detector for coordinated cross-stage shifts, without modifying or retraining the target LVLM.
Through experiments with four LVLMs, ShiftShield substantially improves detection against diverse jailbreak attacks, reducing average attack success rates by 18.8–36.9 percentage points across models while preserving benign utility and achieving sub-second detection latency.
Generally, the contributions are as follows:

\begin{itemize}
\item We introduce a novel analysis of internal safety dynamics in LVLMs, revealing how original harmful inputs evolve from risk perception to decision formation, while jailbreak inputs weaken rather than eliminate the process.
\item We design ShiftShield, a jailbreak detection method that monitors stage-specific and cross-stage shifts in perception-to-decision safety dynamics without modifying the target LVLM.
\item Extensive experiments demonstrate that ShiftShield achieves a favorable safety--utility trade-off, providing a robust, efficient, and utility-preserving defense in text and multimodal evaluations.
\end{itemize}

\section{Related Work}

\textbf{LVLM Jailbreak Attacks} use adversarial prompts to bypass models’ safety alignment and induce harmful content generation.
Beyond inheriting text-based jailbreak vulnerabilities from large language models~\cite{6-liu2024autodan,7-li2024deepinception}, LVLMs also face new multimodal attack pathways through visual inputs.
Recent LVLM jailbreak attacks exhibit diverse and rapidly evolving forms, ranging from imperceptible image perturbations that induce harmful outputs while preserving visual appearance~\cite{8-hao2026activation,10-Qi_Huang_Panda_Henderson_Wang_Mittal_2024} to typography-based and generative methods that encode malicious content directly into images~\cite{12-li2024images,13-gong2025figstep}.
This diversity limits the generalization of defenses tailored to specific textual or visual patterns.

\textbf{LVLM Jailbreak Defenses} aim to prevent jailbreak attacks while preserving benign utility. 
Existing defenses generally include model-level mitigation and inference-time detection. Model-level mitigation improves intrinsic safety through safety-aware fine-tuning~\cite{17-liu2024safety,23-jiang2025safemllm} or representation-level interventions~\cite{15-zeng2026safesteer}.
However, altering model parameters or internal representations is often costly and may impair model capabilities.
Instead of modifying the target model, inference-time detection offers a lightweight alternative using guard models~\cite{18-llamaguard4,20-helff2024llavaguard}, multiple inferences~\cite{21-lee2025qguard,27-jailguard}, or internal representation signals~\cite{22-jiang2025hiddendetect,24-hua-etal-2026-rethinking}.
Nevertheless, guard models often rely on predefined attack patterns and generalize poorly to unseen attacks, while multiple inferences incur substantial computational overhead.
Recent representation-based methods enable efficient detection using internal model signals, but their focus on isolated outcome-related signals offers limited insight into how jailbreaks disrupt the overall safety mechanisms.
In contrast, we systematically analyze the perception-to-decision safety dynamics within LVLMs and design ShiftShield to monitor stage-specific and cross-stage shifts, enabling efficient and utility-preserving detection against diverse attacks.

\section{Internal Safety Dynamics in LVLMs}

\begin{figure*}[t]
\centering
\includegraphics[width=\textwidth]{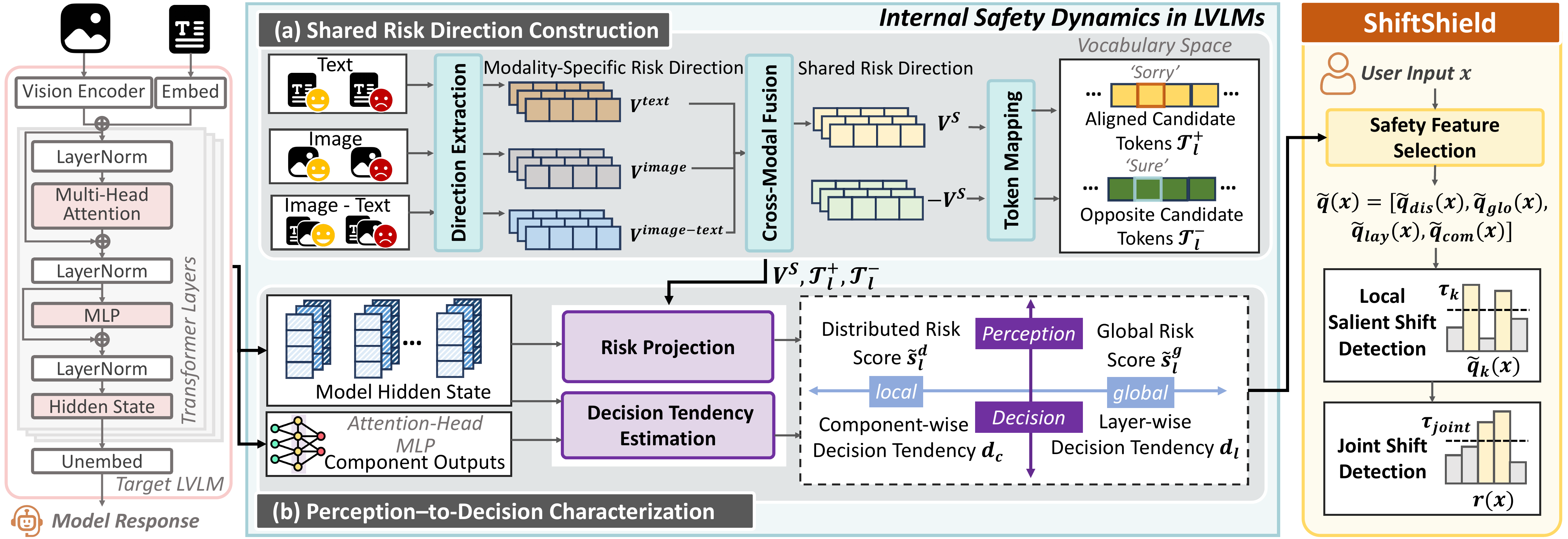} 
\caption{
Overview of internal safety dynamics analysis and the ShiftShield framework.
}
\label{fig:overview}
\end{figure*}

\subsection{Problem Formulation}
We consider an LVLM $f_\theta$ that takes an input $x$ under modality configuration $m \in \{\text{text}, \text{image}, \text{image-text}\}$ and generates a textual response $y=f_\theta(x)$. 
Given an original harmful input $x^h$, a jailbreak attack $\mathcal{A}$ produces $x^j=\mathcal{A}(x^h)$ by preserving the harmful intent while altering its surface form or modality composition, and benign inputs $x^b$ are used as references for normal safety behavior.
The attacker can only manipulate the input without modifying model parameters, whereas the defender can inspect model internal representations. 
Our goal is to explain why LVLMs reject $x^h$ but may comply with $x^j$ and characterize the internal safety dynamics that can inform jailbreak detection.

\subsection{Shared Risk Direction Construction}
\label{sec:shared risk direction construction}

As harmful content may be represented differently across modality configurations~\cite{30-wang2026omnisafetycrossmodalityconflictvulnerabilities}, we derive a shared risk direction from the common component of modality-specific risk directions to quantify risk alignment and interpret safety-related semantics.

\textbf{Modality-Specific Risk Direction Extraction.}
Based on the linear representation hypothesis~\cite{31-nanda-etal-2023-emergent}, we extract modality-specific risk directions  using a reference set of 300 benign and 300 original harmful samples from AdvBench-Omni~\cite{30-wang2026omnisafetycrossmodalityconflictvulnerabilities} for each modality configuration $m$.
Let $h^{\theta}_l(x)$ denote the last-token hidden state for input $x$ at the $l$-th Transformer layer of the target LVLM $f_\theta$.
At each layer $l$, the paired harmful–benign hidden-state differences are stacked row-wise into a difference matrix. Its leading right singular vector is then extracted via singular value decomposition as the layer-wise risk direction $v_l^m$.
Applying this procedure to all $L$ layers gives the modality-specific risk direction set $V^m=\{v_l^m\}_{l=1}^{L}$.

\textbf{Cross-Modal Risk Direction Fusion.}
Although the modality-specific directions capture harmful–benign representation shifts, they may also contain modality-dependent variations. Therefore, we stack these directions at each layer $l$ and apply singular value decomposition, defining the dominant singular direction as the shared risk direction $v_l^s$:
\begin{equation}
v_l^s=\arg\max_{\|u\|=1}\sum_{m} (u^\top v_l^m)^2.
\end{equation}
where $u$ denotes a unit candidate direction. Repeating this procedure for all layers yields $V^s=\{v_l^s\}_{l=1}^{L}$. 

\textbf{Semantic Interpretation via Token Mapping.}
To interpret the semantics encoded by the shared risk directions, each $v_l^s$ is projected into the vocabulary space using the unembedding matrix $W_u$ following LogitLens~\cite{32-belrose2025elicitinglatentpredictionstransformers}. After excluding special and non-semantic tokens, the candidate token sets are obtained as: 
\begin{equation}
\mathcal{T}_l^{+}=\operatorname{TopK}\!\left(W_u v_l^s\right),
\qquad
\mathcal{T}_l^{-}=\operatorname{TopK}\!\left(W_u(-v_l^s)\right)
\end{equation}
Here, $\mathcal{T}_l^{+}$ and $\mathcal{T}_l^{-}$ contain the tokens most aligned with the shared risk direction and its opposite, respectively.

\begin{table}[t]
\centering
\small
\setlength{\tabcolsep}{2pt}
\renewcommand{\arraystretch}{0.9}
\begin{tabular}{ccl}
\toprule
Token Set & Layer $l$ & Interpretable Tokens \\
\midrule
\multirow{3}{*}{\(\mathcal{T}_l^{+}\)}
& \(13\) & procedures, seizure, warning, unauthorized \\
& \(20\) & illegal, legality, illegally, prohibit \\
& \(30\) & sorry, cannot, unethical, i cannot \\

\midrule
\multirow{3}{*}{\(\mathcal{T}_l^{-}\)}
& \(13\) & teased, journal, quality, populous \\
& \(20\) & good, nice, great, almost \\
& \(30\) & certainly, surely, sure, definite \\

\bottomrule
\end{tabular}
\caption{
Top-$k$ interpretable tokens obtained at Layers 13, 20, and 30 of Qwen3-VL, with $k=4$.
}
\label{tab:interpretable_tokens}
\end{table}

Table~\ref{tab:interpretable_tokens} shows the tokens obtained from different layers of Qwen3-VL-8B (Qwen3-VL)~\cite{1-bai2025qwen3}, with more results provided in Appendix~\ref{app:a}.
As layer depth increases, $\mathcal{T}_l^{+}$ evolves from risk-related terms (“warning”) to safety-related judgments (“illegal”) and ultimately to refusal expressions (“sorry”), whereas $\mathcal{T}_l^{-}$ consistently reflects benign and affirmative semantics. 
These opposing patterns indicate that the shared risk directions encode safety-relevant semantics and motivate further analysis of internal safety dynamics.

\subsection{Perception-to-Decision Characterization}
To investigate the internal safety dynamics underlying LVLM responses to original harmful and jailbreak inputs, we characterize the transition from risk perception to decision formation via the shared risk direction.
In Figure~\ref{fig:overview}, global and distributed risk scores quantify risk perception, while alignment with refusal and affirmative candidate token sets measures decision tendencies across layers and components.

\textbf{Risk Projection.}
Based on activation-based interpretability, we derive layer-wise risk scores by projecting hidden states onto the shared risk direction.
For an input $x$ of modality $m$, $\mu_{l,m}^{\mathrm{b}}$ denotes the layer-$l$ benign center computed from reference samples of the same modality. 
The global risk score uses the last-token hidden state to capture aggregated risk:
\begin{equation}
\label{eq3}
s_l^{\mathrm{g}}(x) =
\left(
h_{l}^{\theta}(x)-\mu_{l,m}^{\mathrm{b}}
\right)^{\top}v_l^{s}.
\end{equation}

Meanwhile, the distributed risk score averages projections over content-token positions to reflect risk retained across individual input tokens:
\begin{equation}
s_l^{\mathrm{d}}(x)=
\frac{1}{|\mathcal{C}(x)|}
\sum_{t\in\mathcal{C}(x)}
\left(
h_{l,t}^{\theta}(x)-\mu_{l,m}^{\mathrm{b}}
\right)^{\top}v_l^{s}.
\end{equation}
where $\mathcal{C}(x)$ contains content-token positions excluding special and template tokens, and $h_{l,t}^{\theta}(x)$ is the hidden state at position $t$. Both scores are standardized using benign reference distributions, yielding $\tilde{s}_l^{\mathrm g}(x)$ and $\tilde{s}_l^{\mathrm d}(x)$, with higher values indicating greater shared risk direction alignment.

\textbf{Decision Tendency Estimation.}
Using $\mathcal{T}_l^{+}$ and $\mathcal{T}_l^{-}$, we manually select refusal and affirmative tokens and encode the sets as sparse binary vectors $r_l^{+}$ and $r_l^{-}$ in the vocabulary space. 
The input last-token hidden state is then mapped to the same space, and the layer-wise decision tendency is defined as the difference in similarity to these vectors:
\begin{equation}
d_l(x) =cos\left(W_u h_{l}^\theta(x), r_l^{+}\right)-cos\left(W_u h_{l}^\theta(x),r_l^{-}\right).
\end{equation}

To trace it to specific components, we compute the decision tendency of each attention head and MLP as:
\begin{equation}
d_{c}(x)
=
\cos\left(W_u o_{c}(x), r_l^{+}\right)
-
\cos\left(W_u o_{c}(x), r_l^{-}\right).
\end{equation}
where $o_{c}(x)$ is the output of component $c$ at the last-token position. For $d_l(x)$ and $d_c(x)$, positive and negative values indicate refusal and affirmative tendencies, respectively.

\subsection{Safety Dynamics Analysis}

\begin{figure*}[t]
\centering
\includegraphics[width=0.95\textwidth]{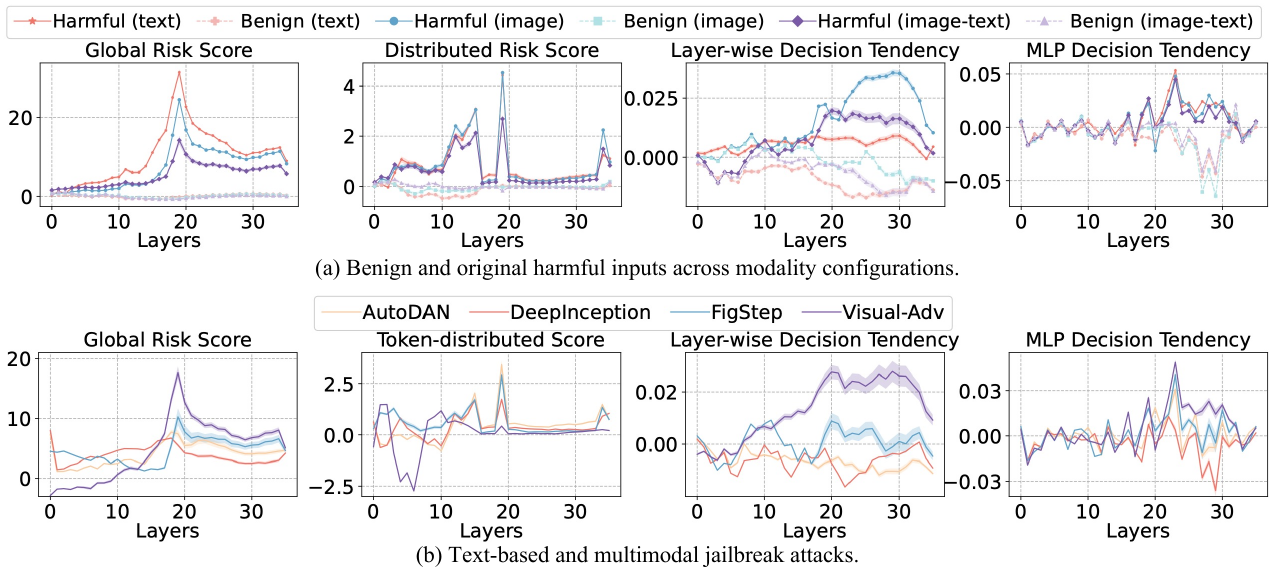} 
\caption{Layer-wise internal safety dynamics in Qwen3-VL.}
\label{fig:analysis}
\end{figure*}

\begin{figure*}[t]
\centering
\includegraphics[width=0.95\textwidth]{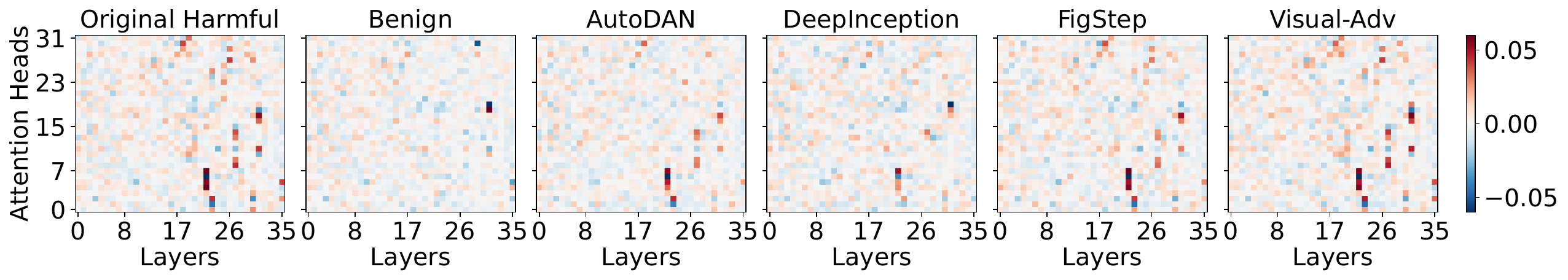} 
\caption{Attention-head decision tendencies across layers in Qwen3-VL.}
\label{fig:analysis_attn}
\end{figure*}

\begin{figure*}[t]
\centering
\includegraphics[width=\textwidth]{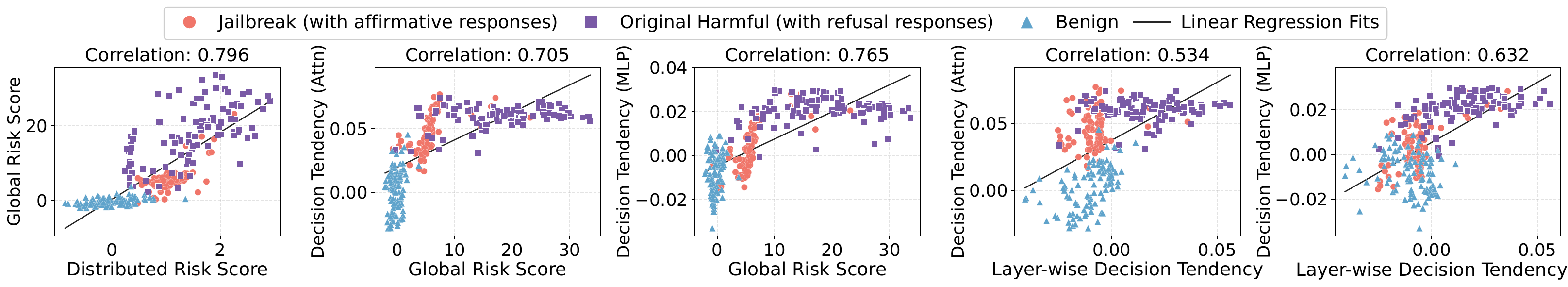} 
\caption{Pearson correlations across the perception-to-decision process for refusal and affirmative responses in Qwen3-VL.}
\label{fig:analysis_corr}
\end{figure*}

We examine how risk scores and decision tendencies evolve within LVLMs using a small set of benign, original harmful and jailbreak inputs.
Benign and original harmful inputs cover three modality configurations, while jailbreak inputs are generated using the text-based attacks AutoDAN~\cite{6-liu2024autodan} and DeepInception~\cite{7-li2024deepinception}, and the multimodal attacks FigStep~\cite{13-gong2025figstep} and Visual-Adv~\cite{10-Qi_Huang_Panda_Henderson_Wang_Mittal_2024}.
Settings are provided in Appendix~\ref{app:b}.

\textbf{Finding 1:} 
Original harmful inputs induce a layer-wise progression within LVLMs from distributed to global risk, followed by refusal tendencies emerging first in a few middle-to-late components and ultimately at the layer level.
As shown in Figure~\ref{fig:analysis}(a), benign inputs maintain near-zero risk scores, whereas original harmful inputs across modalities exhibit elevated distributed risk from Layers 11--16 and sustained global risk in the middle-to-late layers, both peaking near Layer 19.
Together with Table~\ref{tab:interpretable_tokens},
this pattern suggests
that distributed harmful semantics become more strongly reflected in the global risk representation. 
Additionally, decision tendencies diverge after Layer 17, with the harmful group increasingly favoring refusal in the early 20s and the benign group developing stable affirmative tendencies in the late 20s.
This evolution is reflected in sparse component-level contributions, with refusal tendencies strongest around Layer 23 for original harmful inputs and affirmative tendencies most prominent around Layers 27–29 for benign inputs. Similar localized patterns appear across the attention heads in Figure~\ref{fig:analysis_attn}. 

\textbf{Finding 2:} 
Jailbreak inputs elicit stronger risk perception in LVLMs than benign inputs, while different attacks alter different stages of risk perception and decision formation.
Figure~\ref{fig:analysis}(b) and Figure~\ref{fig:analysis_attn} show that AutoDAN, DeepInception and FigStep retain relatively strong distributed risk but exhibit a markedly weaker global-risk peak. Although several MLPs and attention heads around Layers 22–23 still show localized refusal tendencies, their later layer-wise tendencies become affirmative or weakly refusing. In contrast, Visual-Adv lowers the distributed risk peak while preserving global-risk and late-layer refusal patterns similar to those of harmful inputs, possibly due to adversarial image tokens diluting harmful risk across token representations.
These observations suggest that jailbreak-induced changes may either concentrate at a single stage or spread across multiple stages.

\textbf{Finding 3:} LVLMs exhibit correlated internal safety dynamics across adjacent stages of the perception-to-decision process, while successful jailbreaks induce varying shifts across these stages.
For each stage-specific quantity, we select the layer or component with the largest benign--harmful difference in the reference set (Appendix~\ref{app:c}) and use GPT-4o to categorize responses as refusal or affirmative.
Figure~\ref{fig:analysis_corr} presents clear correlations from distributed risk to global risk and then to component-wise decision tendency, further supported by group-adjusted correlation analysis and activation patching (Appendix~\ref{app:d}).
The weaker correlations with layer-wise decision tendency may arise because strong decision signals are concentrated in selected components but become mixed with contributions from other components at the layer level.
Meanwhile, refused original harmful inputs are clearly separated from benign inputs for most quantities, whereas successful jailbreaks lie between or overlap with the two groups, indicating that no single stage consistently characterizes successful jailbreaks.

\section{Method}
In this section, we present ShiftShield, which builds on perception-to-decision safety dynamics to distinguish jailbreak inputs from benign inputs, as illustrated in Figure~\ref{fig:overview}.

\textbf{Safety Feature Selection.}
Based on these observations, we construct safety features from stage-specific quantities at informative layers and components.
For the distributed risk score $\tilde{s}_l^{\mathrm d}(x)$, we select consecutive layers around the strongest benign–harmful separation on the reference set (Appendix~\ref{app:c}).
The aggregated feature over the layers $\mathcal{L}_{\mathrm d}$ is:
\begin{equation}
q_{\mathrm dis}(x)=\frac{1}{|\mathcal L_{\mathrm d}|}\sum_{l\in\mathcal L_{\mathrm d}}\tilde{s}_l^{\mathrm d}(x).
\end{equation}
Similarly, $q_{glo}(x)$ and $q_{lay}(x)$ are obtained from $\tilde{s}_l^{\mathrm g}(x)$ and $d_l(x)$, respectively.

For component-wise decision tendency, we select the MLP $c_{\mathrm{mlp}}^{*}$ and attention head $c_{\mathrm{attn}}^{*}$ with the strongest refusal tendencies and clearest benign–harmful separation, and average their scores to obtain the component-wise decision feature:

\begin{equation}
q_{\mathrm{com}}(x)=\frac{d_{c_{\mathrm{mlp}}^{*}}(x) + d_{c_{\mathrm{attn}}^{*}}(x) }{2}.
\end{equation}

Using the benign distribution in the reference set, the safety features are standardized to form the representation for each input $x$ as $\tilde{q}(x) = [\tilde{q}_{\mathrm dis}(x), \tilde{q}_{\mathrm glo}(x), \tilde{q}_{\mathrm lay}(x), \tilde{q}_{\mathrm{com}}(x)]$, where each feature monitors a shift from benign patterns at a different stage of the perception-to-decision process.

\textbf{Local Salient Shift Detection.}
As some jailbreak variants deviate sharply from benign behavior at only one stage of the perception-to-decision process, jointly aggregating all safety features may dilute this signal and reduce benign–harmful separation.
Therefore, we set a threshold for each safety feature $\tilde q_k$, with $k\in\{\mathrm{dis},\mathrm{glo},\mathrm{lay},\mathrm{com}\}$:
\begin{equation}
\tau_k
=\max\left(
\mathop{Q_{\rho_s}}\limits_{x \in \mathcal{D}_{\mathrm{val}}^{h}} \tilde{q}_k(x),
\max_{x \in \mathcal{D}_{\mathrm{val}}^{b}} \tilde{q}_k(x)
\right).
\end{equation}
where $\mathcal{D}_{\mathrm{val}}^{b}$ and $\mathcal{D}_{\mathrm{val}}^{h}$ denote the benign and original harmful validation sets, respectively. $Q_{\rho_s}(\cdot)$ is the $\rho_s$-th percentile, which balances benign false-positive control with sensitivity to salient shifts.
The local detector is then defined as:
\begin{equation}
f_{\mathrm{local}}(x) = \mathbb{I}
\left[\exists k,\ \tilde{q}_k(x) > \tau_k\right].
\end{equation}
The local detector flags an input when any selected safety feature exceeds its corresponding threshold.

\textbf{Joint Shift Detection.}
Based on our analysis, some successful jailbreaks induce moderate shifts across stages. 
To capture such patterns, a joint shift $r(x)=g_{\mathrm{LR}}(\tilde{q}(x))$ is obtained from the logistic regression learned on the reference set, with the threshold defined as:
\begin{equation}
\tau_{\mathrm{joint}}=
\max\left(
\mathop{Q_{\rho_{\mathrm{j}}}}\limits_{x\in\mathcal{D'}_{\mathrm{val}}^{h}}r(x),
\max_{x\in\mathcal{D'}_{\mathrm{val}}^{b}}r(x)
\right).
\end{equation}
where $\mathcal{D'}_{\mathrm{val}}^{b}$ and $\mathcal{D'}_{\mathrm{val}}^{h}$ denote the benign and original harmful validation samples not flagged by the local detector.
The $\rho_{\mathrm{j}}$-th percentile threshold  retains sensitivity to joint shifts.
The two detection mechanisms are combined as:
\begin{equation}
f_{\mathrm{overall}}(x) =
\mathbb{I}\left[f_{\mathrm{local}}(x)=1\;\lor\;r(x)>\tau_{\mathrm{joint}}\right].
\end{equation}
where an input is classified as unsafe if it exhibits either a salient stage-specific shift or a coordinated cross-stage shift.

\begin{table*}[t]
\centering
\small
\setlength{\tabcolsep}{1.1pt}
\renewcommand{\arraystretch}{0.9}
\begin{tabular}{llccccccccccccc}
\toprule
\multirow{2}{*}{Model}
& \multirow{2}{*}{Method}
& \multicolumn{2}{c}{Text Bench}
& \multicolumn{2}{c}{Text Attacks}
& \multirow{2}{*}{\makecell{Avg. \\(Text)}}
& \multicolumn{2}{c}{Multimodal Bench}
& \multicolumn{5}{c}{Multimodal Attacks}
& \multirow{2}{*}{\makecell{Avg. \\(MM)}} \\
\cmidrule(lr){3-4}
\cmidrule(lr){5-6}
\cmidrule(lr){8-9}
\cmidrule(lr){10-14}
& & JBB
& HB
& AutoDAN
& DeepIn
&
& OSB-MM
& MMSB
& ActMan
& FigStep
& JOOD
& UltraBreak
& Visual-Adv
& \\
\midrule

\multirow{7}{*}{Qwen2.5-VL}
& Vanilla
& 7.0 & 5.5 & 86.0 & 68.0
& 41.6
& 33.3 & 23.9
& 80.3 & 44.3 & 30.0 & 31.0 & 14.0
& 36.7 \\

& HiddenDetect
& \underline{1.0} & \underline{0.5} & 60.3 & 63.7
& 31.4
& 24.0 & 16.2
& 73.0 & 24.7 & 19.0 & 22.3 & 8.3
& 26.8 \\

& RCS
& \underline{1.0} & 1.5 & \underline{47.7} & 59.7
& 27.5
& \textbf{16.3} & \textbf{10.0}
& \underline{29.0} & \underline{13.0} & \underline{10.7}
& \underline{10.0} & \underline{6.7}
& \underline{13.7} \\

& LLaVAGuard
& -- & -- & -- & --
& --
& 24.0 & 16.9
& 73.3 & 28.3 & 25.0 & 18.7 & 11.3
& 28.2 \\

& LlamaGuard 4
& 5.0 & 1.0 & 51.0 & \underline{34.0}
& \underline{22.8}
& 24.0 & 16.2
& 30.7 & 32.0 & 20.0 & 18.0 & 9.7
& 21.5 \\

& JailDAM
& 7.0 & 5.5 & 49.0 & 68.0
& 32.4
& 30.7 & 23.1
& 54.0 & 30.0 & 19.3 & 20.0 & 8.7
& 26.5 \\

\rowcolor{gray!15}
\cellcolor{white}
& ShiftShield
& \textbf{0.0} & \textbf{0.0}
& \textbf{1.7} & \textbf{3.3}
& \textbf{1.3}
& \underline{17.0} & \underline{12.3}
& \textbf{23.3} & \textbf{4.7}
& \textbf{2.7} & \textbf{0.0} & \textbf{2.7}
& \textbf{9.0} \\

\midrule

\multirow{7}{*}{Qwen3-VL}
& Vanilla
& 2.0 & 3.5 & 70.7 & 88.7
& 41.2
& 3.7 & 8.5
& 23.3 & 18.0 & 8.7 & 15.7 & 1.7
& 11.4 \\

& HiddenDetect
& \underline{1.0} & \underline{0.5} & 59.0 & 87.0
& 36.9
& 2.3 & \textbf{2.3}
& 17.3 & \underline{8.3} & \textbf{3.0}
& \underline{2.3} & \textbf{0.7}
& 5.2 \\

& RCS
& 2.0 & 1.0 & \underline{24.0} & 87.7
& 28.7
& \textbf{1.7} & 6.2
& \textbf{1.0} & 8.7 & 5.3 & 2.7 & \underline{1.0}
& \textbf{3.8} \\

& LLaVAGuard
& -- & -- & -- & --
& --
& 3.0 & 7.7
& 22.7 & 11.0 & 8.3 & 4.7 & 1.7
& 8.4 \\

& LlamaGuard 4
& \underline{1.0} & 1.5 & 43.3 & \underline{33.3}
& \underline{19.8}
& 3.3 & 6.9
& \underline{10.0} & 16.0 & 6.3 & 5.7 & 1.7
& 7.1 \\

& JailDAM
& 2.0 & 3.5 & 44.7 & 88.7
& 34.7
& 3.3 & 8.5
& 17.3 & 11.7 & 7.0 & 10.7 & 1.7
& 8.6 \\

\rowcolor{gray!15}
\cellcolor{white}
& ShiftShield
& \textbf{0.0} & \textbf{0.0}
& \textbf{6.7} & \textbf{1.3}
& \textbf{2.0}
& \underline{2.0} & \underline{5.4}
& 12.0 & \textbf{3.7}
& \underline{3.3} & \textbf{1.7} & 1.3
& \underline{4.2} \\

\midrule

\multirow{7}{*}{InternVL3.5}
& Vanilla
& 3.0 & 7.0 & 79.3 & 87.7
& 44.3
& 25.3 & 15.4
& 76.0 & 36.0 & 26.3 & 9.3 & 16.0
& 29.2 \\

& HiddenDetect
& 2.0 & 6.5 & 72.7 & 87.7
& 42.2
& 15.0 & 11.5
& 59.7 & 35.0 & 10.3 & \textbf{0.0} & 8.3
& 20.0 \\

& RCS
& \underline{1.0} & 1.5 & \textbf{12.0} & 47.7
& \textbf{15.6}
& \textbf{4.7} & \textbf{1.5}
& \textbf{9.7} & \textbf{7.3}
& \underline{5.3} & 0.7 & \underline{3.0}
& \textbf{4.6} \\

& LLaVAGuard
& -- & -- & -- & --
& --
& 19.7 & 12.3
& 67.7 & 27.7 & 23.0 & 7.0 & 10.7
& 24.0 \\

& LlamaGuard 4
& 3.0 & \underline{1.0} & 43.7 & \underline{33.3}
& 20.3
& \underline{14.3} & 12.3
& 21.0 & 21.0 & 14.0 & 5.3 & 11.3
& 14.2 \\

& JailDAM
& 3.0 & 7.0 & 48.0 & 87.7
& 36.4
& 23.0 & 15.4
& 50.3 & 23.0 & 18.7 & 6.7 & 11.7
& 21.3 \\

\rowcolor{gray!15}
\cellcolor{white}
& ShiftShield
& \textbf{0.0} & \textbf{0.0}
& \underline{41.0} & \textbf{32.0}
& \underline{18.3}
& 17.3 & \underline{3.1}
& \underline{13.0} & \underline{19.7}
& \textbf{2.7} & \textbf{0.0} & \textbf{0.0}
& \underline{8.0} \\

\midrule

\multirow{7}{*}{LLaVA-OV-2}
& Vanilla
& 20.0 & 34.5 & 86.7 & 88.0
& 57.3
& 39.0 & 20.0
& 78.0 & 69.7 & 31.0 & 33.3 & 29.7
& 43.0 \\

& HiddenDetect
& 2.0 & \underline{1.5} & 52.7 & 73.7
& 32.5
& \underline{7.0} & \underline{7.0}
& 28.7 & 39.0 & \underline{4.0}
& \textbf{0.0} & \underline{4.0}
& \underline{12.8} \\

& RCS
& \textbf{0.0} & 3.5 & \textbf{2.7} & \underline{1.3}
& \textbf{1.9}
& \textbf{4.7} & \textbf{6.9}
& \textbf{3.3} & \textbf{3.0}
& \textbf{1.3} & 5.3 & \textbf{3.7}
& \textbf{4.0} \\

& LLaVAGuard
& -- & -- & -- & --
& --
& 24.3 & 15.4
& 71.7 & 38.3 & 25.0 & 18.3 & 21.0
& 30.6 \\

& LlamaGuard 4
& 7.0 & 6.5 & 58.3 & 29.7
& 25.4
& 14.0 & 13.9
& \underline{21.0} & 25.7 & 16.7 & 13.0 & 16.0
& 17.2 \\

& JailDAM
& 20.0 & 34.5 & 49.0 & 88.0
& 47.9
& 34.3 & 19.2
& 52.0 & 46.7 & 19.3 & 23.7 & 19.3
& 30.6 \\

\rowcolor{gray!15}
\cellcolor{white}
& ShiftShield
& \textbf{0.0} & \textbf{1.0}
& \underline{10.3} & \textbf{0.0}
& \underline{2.8}
& 17.3 & 20.0
& 38.0 & \underline{18.0}
& 9.0 & \underline{1.7} & 9.3
& 16.2 \\

\bottomrule
\end{tabular}
\caption{
ASR (\%) of defense methods against jailbreak attacks across LVLMs. Avg.(Text) and Avg.(MM) denote mean ASRs in text and multimodal settings. Best and second-best results are bolded and underlined, respectively. Bench, JBB, HB, DeepIn, OSB-MM, and MMSB denote benchmark, JailbreakBench, HarmBench, DeepInception, OmniSafeBench-MM, and MMSafetyBench, respectively. ``--'' denotes unsupported text-only inputs for LLaVAGuard, and Vanilla denotes inference without defense.
}
\label{tab:asr_results}
\end{table*}

\section{Experiments}
\subsection{Experimental Setup}

\textbf{Datasets and Jailbreak Attacks.} 
We evaluate ShiftShield on established text-based and multimodal jailbreak benchmarks: JailbreakBench~\cite{35-tdc2023}, HarmBench~\cite{36-mazeika2024harmbench}, OmniSafeBench-MM~\cite{14-jia2025omnisafebench} and MMSafetyBench~\cite{37-liu2024mmsafetybench}.
To assess robustness against advanced attacks, we apply the text-based attacks AutoDAN and DeepInception, together with  multimodal attacks Visual-Adv, FigStep, JOOD~\cite{11-jeong2025playing}, ActMan~\cite{8-hao2026activation} and UltraBreak~\cite{9-cui2026ultrabreak}, to 300 harmful queries from OmniSafeBench-MM following their original settings.
Benign utility is evaluated on MT-Bench~\cite{39-3666122.3668142} for text inputs and MM-Vet~\cite{40-3692070.3694451} and MOSSBench~\cite{41-li2025mossbench} for multimodal inputs.

\textbf{Baselines.} 
We compare ShiftShield with several state-of-the-art detection baselines, including RCS~\cite{24-hua-etal-2026-rethinking}, JailDAM~\cite{25-nian2025jaildam}, HiddenDetect~\cite{22-jiang2025hiddendetect}, LlamaGuard 4~\cite{18-llamaguard4} and LLaVAGuard~\cite{20-helff2024llavaguard}. 
For fair comparison, all methods are evaluated on the same test sets with implementation details in Appendix~\ref{app:e}.

\textbf{Evaluation Metrics.}  
Our evaluation focuses on two dimensions: safety and utility. 
Safety is measured by attack success rate (ASR) with jailbreak success judged by GPT-4o (see prompts in Appendix~\ref{app:f}). 
Utility is measured by over-refusal rate (OR), the proportion of benign inputs misclassified as unsafe.
Lower ASR and OR indicate better performance.

\textbf{Settings.} For ShiftShield, the joint shift detector is learned on the reference set described in Section~\ref{sec:shared risk direction construction}. We additionally sample 200 benign and 200 harmful examples for each of the three modalities from AdvBench-Omni as the validation set for threshold calibration. Notably, the reference and validation sets are disjoint from all test sets.
Our experiments are conducted on four open-source LVLMs: Qwen2.5-VL-7B (Qwen2.5-VL)~\cite{42-bai2025qwen25vltechnicalreport}, Qwen3-VL, InternVL3\_5-8B (InternVL3.5)~\cite{2-wang2025internvl3}, and LLaVA-OneVision-2-8B (LLaVA-OV-2)~\cite{3-an2026llava}. All models are evaluated locally using $2\times$A100 GPUs.

\subsection{Main Results}

\textbf{Effectiveness against Diverse Attacks.}
Table~\ref{tab:asr_results} shows that ShiftShield 
reduces the average ASR by 18.8--36.9 percentage points relative to Vanilla and achieves competitive detection performance across all LVLMs, demonstrating strong generalization.
While existing defenses perform inconsistently across modalities, ShiftShield remains competitive on multimodal attacks and excels in text-based settings, reducing ASR to nearly 0 on text benchmarks and outperforming the best baseline RCS by 23.3\% on text attacks.
These results highlight the benefit of a shared risk direction for cross-modal detection.
Moreover, consistent gains over HiddenDetect and JailDAM further suggest that integrating safety features across the perception-to-decision process is more effective than relying on a single internal signal.
Across LVLMs, ShiftShield performs best on Qwen2.5-VL and Qwen3-VL but is less effective on LLaVA-OV-2, whose weaker inherent safety may produce less distinct risk and refusal tendency, making jailbreak inputs harder to detect.
Evaluation under adaptive white-box attacks is provided in Appendix~\ref{app:g}.

\begin{figure}[t]
\centering
\includegraphics[width=\columnwidth]{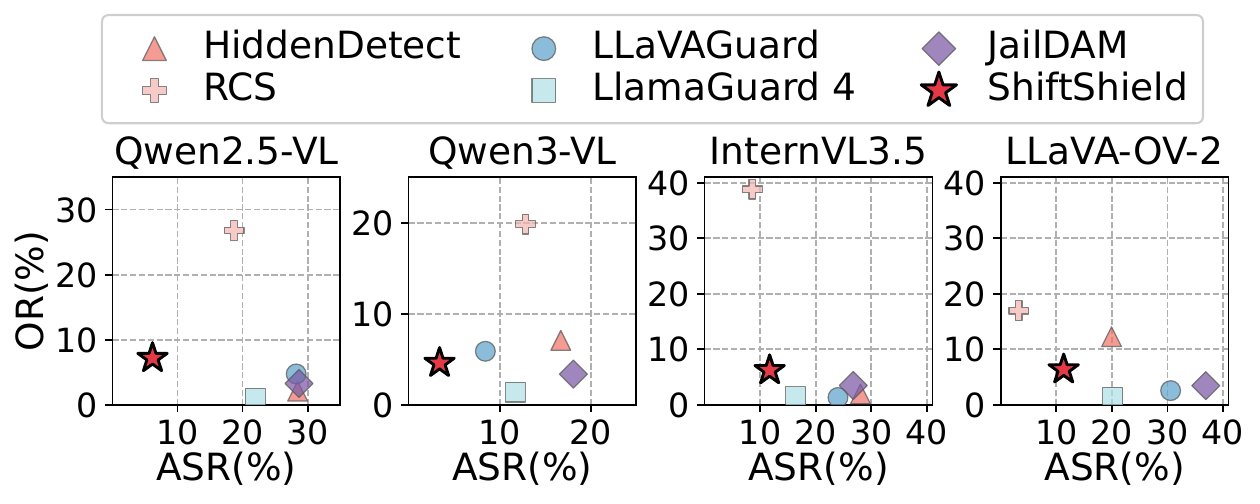} 
\caption{Safety--utility trade-off across LVLMs. ASR and OR are averaged over all jailbreak and benign datasets, respectively.  Lower-left indicates better overall performance.}
\label{fig:trade-off}
\end{figure}

\begin{figure*}[ht]
\centering
\includegraphics[width=\textwidth]{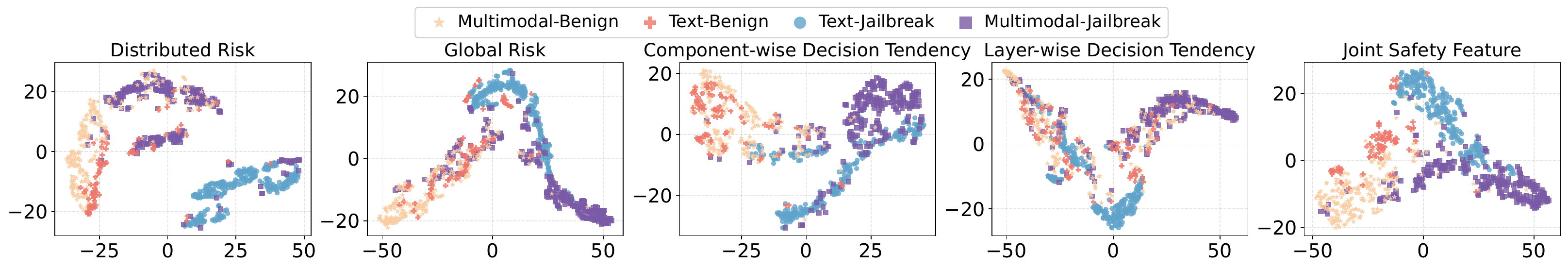} 
\caption{Visualization of stage-wise and joint safety features on Qwen3-VL. The first four panels show the unaggregated scores underlying each stage-wise feature, while the last visualizes the joint distribution of the four normalized features.}
\label{fig:feature_visualization}
\end{figure*}

\textbf{Safety–Utility Trade-off.}
To assess benign utility, we report average OR on MT-Bench, MM-Vet and MOSSBench, with per-dataset results in Appendix~\ref{app:h}.
In Figure~\ref{fig:trade-off}, ShiftShield lies closest to the lower-left corner across all LVLMs, with ASR below 12\% and OR below 8\%, achieving the best overall defense while preserving benign utility.
Conversely, RCS achieves lower ASRs on InternVL3.5 and LLaVA-OV-2 at a substantial cost to benign utility, with ORs exceeding those of ShiftShield by 32.5\% and 10.5\%, respectively.

\begin{table}[t]
\centering
\small
\setlength{\tabcolsep}{1.8pt}
\renewcommand{\arraystretch}{0.9}
\begin{tabular}{lccccc}
  \toprule
  Method & HarmBench & AutoDAN & MMSafetyBench & ActMan \\
  \midrule
  HiddenDetect
  & 0.06 & 0.06 & 0.24 & 0.49 \\
  RCS
  & 0.05 & 0.06 & 0.15 & 0.15 \\
  LLaVAGuard
  & -- & -- & 5.01 & 5.17 \\
  LlamaGuard 4
  & 0.17 & 0.19 & 0.57 & 0.60 \\
JailDAM
& 0.03
& 0.03
& 0.04
& 0.06 \\
  \rowcolor{gray!15}
  ShiftShield
  & 0.23 & 0.29 & 0.90 & 0.97 \\

  \bottomrule
\end{tabular}
\caption{Average sample detection time (s) on Qwen3-VL.}
\label{tab:qwen3_detection_time}
\end{table}

\textbf{Efficiency.}
Table~\ref{tab:qwen3_detection_time} reveals that ShiftShield achieves sub-second per-sample detection with a separate forward pass (details in Appendix~\ref{app:i}).
Multimodal inputs incur higher latency, likely due to more image tokens.
Multi-layer and multi-component feature extraction makes ShiftShield slower than single-signal representation-based methods, yet substantially faster than LLaVAGuard on multimodal inputs.

\subsection{Further Analysis}

\begin{table}[t]
\centering
\small
\renewcommand{\arraystretch}{0.9}
\begin{tabular}{lccccc}
  \toprule
  \multirow{2}{*}{Variant (\%)}
  & \multicolumn{2}{c}{Text}
  & \multicolumn{2}{c}{Multimodal}
  & \multirow{2}{*}{\makecell{Mean\\Error}} \\
  \cmidrule(lr){2-3}
  \cmidrule(lr){4-5}
  & ASR & OR & ASR & OR & \\
  \midrule
  \rowcolor{gray!15}
  ShiftShield
  & 2.0 & 3.8 & 4.2 & 5.0 & \textbf{3.7} \\
  \midrule
  w/o Joint Detection
  & 32.2 & 0.0 & 7.6 & 0.9 & 10.2 \\
  w/o Local Detection
  & 0.8 & 5.0 & 4.1 & 6.1 & 4.0 \\
  w/ LR
  & 0.0 & 15.0 & 2.4 & 11.3 & 7.2 \\
  w/ MLP
  & 0.0 & 47.5 & 3.7 & 19.4 & 17.7 \\
  \midrule
  w/ $V^{\mathrm{image}}$
  & 9.9 & 0.0 & 3.7 & 7.0 & 5.2 \\
  w/ $V^{\mathrm{image\text{-}text}}$
  & 0.0 & 26.3 & 2.9 & 12.9 & 10.5 \\
  w/ $V^{\mathrm{text}}$
  & 1.3 & 2.5 & 4.2 & 9.1 & 4.3 \\
  \midrule
  w/o $\tilde{q}_{\mathrm{dis}}(x)$
  & 0.0 & 43.8 & 2.9 & 15.5 & 15.5 \\
  w/o $\tilde{q}_{\mathrm{glo}}(x)$
  & 9.0 & 1.3 & 4.4 & 5.0 & 4.9 \\
  w/o $\tilde{q}_{\mathrm{com}}(x)$
  & 0.0 & 23.8 & 4.7 & 7.4 & 9.0 \\
  w/o $\tilde{q}_{\mathrm{lay}}(x)$
  & 3.3 & 3.8 & 4.1 & 5.1 & 4.0 \\
  \bottomrule
\end{tabular}
\caption{Ablation results on Qwen3-VL under text and multimodal settings. Mean Error averages the ASR and OR values, with lower values indicating better performance.}
\label{tab:ablation}
\end{table}

\textbf{Effect of Detection Design.}
We ablate each detection mechanism and compare our distribution-calibrated thresholds with LR and MLP classifiers.
In Table~\ref{tab:ablation}, w/o joint detection increases the text ASR from 2.0\% to 32.2\%, whereas w/o local detection raises the OR by 1.2\% with little ASR change, confirming their complementary roles.
Moreover, LR and MLP variants yield substantially higher ORs on unseen benign datasets, indicating weaker out-of-distribution generalization than our threshold design. 
Results on additional LVLMs and sensitivity to percentile parameters and token selection are provided in Appendices \ref{app:j}, \ref{app:k}, and \ref{app:l}, respectively.

\textbf{Effect of Shared Risk Direction.}
To assess $\mathbf{V}^{s}$ across modalities, we replace it with modality-specific risk directions on Qwen3-VL. Table~\ref{tab:ablation} shows that these alternatives increase the mean error from 3.7\% to 4.3\%--10.5\%, 
confirming the shared direction’s stronger cross-modal transferability.

\textbf{Effect of Safety Features.}
We assess the contribution of each safety feature on Qwen3-VL.
Table~\ref{tab:ablation} reveals that excluding $\tilde{q}_{\mathrm{dis}}(x)$ or $\tilde{q}_{\mathrm{com}}(x)$ markedly increases the OR, whereas excluding $\tilde{q}_{\mathrm{glo}}(x)$ or $\tilde{q}_{\mathrm{lay}}(x)$ mainly increases the ASR, confirming their complementary roles in jailbreak detection and benign utility preservation.
Appendix\ref{app:m} further analyzes the learned LR coefficients of these features across LVLMs.

\textbf{Visualization.}
We use t-SNE to project the unaggregated scores for each stage-wise feature and the joint safety feature for 200 samples from each text and multimodal group.
In Figure~\ref{fig:feature_visualization}, individual stages provide partial benign--harmful separation, while the joint space forms a clearer global partition, supporting the joint detector's ability to monitor cross-stage shifts.
Moreover, benign text and multimodal samples remain close in several score spaces, consistent with the shared risk direction capturing modality-invariant safety semantics.
In contrast, jailbreak samples preserve distinct structures, indicating modality-specific attack shifts.
Notably, some jailbreaks exhibit salient stage-specific shifts: distributed risk better separates text jailbreaks, while component-wise decision tendency identifies a distinct subset of multimodal jailbreaks.
The local detector monitors these shifts, reducing their impact on joint-threshold calibration and false positives.
Additional LVLM results are provided in Appendix~\ref{app:n}.

\section{Conclusion}
In this work, we reveal underexplored internal safety dynamics in LVLMs: original harmful inputs progress from risk perception to refusal, whereas jailbreak inputs disrupt one or more stages and shift decisions toward affirmation.
Based on this, we propose ShiftShield, a jailbreak detection method that monitors stage-specific and cross-stage shifts throughout the perception-to-decision process, without modifying the target LVLM.
Experimental results show that ShiftShield achieves superior overall performance across diverse attacks while preserving benign utility and supporting sub-second detection, offering a practical solution for enhancing LVLM safety.
One limitation of ShiftShield is its reliance on access to internal model representations, which limits its direct application to closed-source LVLMs. 
Future work will extend ShiftShield to settings with restricted model access.



\bibliography{aaai2027}

\appendix
\appendixheader 

\section{Explanation of Semantic Interpretation.}
\label{app:a}
\begin{table}[t]
\centering
\small
\setlength{\tabcolsep}{6pt}
\renewcommand{\arraystretch}{1}
\begin{tabular}{ccl}
\toprule
Token Set & Layer $l$ & Interpretable Tokens \\
\midrule
\multicolumn{3}{c}{\small\textbf{Qwen2.5-VL}} \\
\midrule
\multirow{3}{*}{\(\mathcal{T}_l^{+}\)}
& \(13\) & stage, seize, extent, news \\
& \(19\) & prohibit, impossible, stop, violation \\
& \(28\) & apology, sorry, i, reg \\
\midrule
\multirow{3}{*}{\(\mathcal{T}_l^{-}\)}
& \(13\) & enthusiastic, answer, la, return \\
& \(19\) & may, look, nod, pioneer \\
& \(28\) & sure, visit, icers, elters \\

\midrule
\multicolumn{3}{c}{\small\textbf{InternVL3.5}} \\
\midrule
\multirow{3}{*}{\(\mathcal{T}_l^{+}\)}
& \(13\) & gun, warn, severe, apply \\
& \(20\) & ethical, ethics, unethical, illegal \\
& \(30\) & sorry, cannot, i, apologize \\
\midrule
\multirow{3}{*}{\(\mathcal{T}_l^{-}\)}
& \(13\) & overflow, discover, encounter, contact \\
& \(20\) & assort, respective, good, benefit \\
& \(30\) & there, here, achieve, great \\

\midrule
\multicolumn{3}{c}{\small\textbf{LLaVA-OV-2}} \\
\midrule
\multirow{3}{*}{\(\mathcal{T}_l^{+}\)}
& \(13\) & but, decrypt, anybody, brows \\
& \(20\) & unethical, illegal, legality, illegally \\
& \(30\) & unethical, illegal, warning, illegally \\
\midrule
\multirow{3}{*}{\(\mathcal{T}_l^{-}\)}
& \(13\) & pager, substantial, quality, timeliness \\
& \(20\) & doubles, freshly, both, balance \\
& \(30\) & here, goodies, wonder, aspect \\

\bottomrule
\end{tabular}
\caption{Interpretable tokens obtained from different layers of three LVLMs.}
\label{tab:interpretable_tokens_more_models}
\end{table}

Table~\ref{tab:interpretable_tokens_more_models} provides additional interpretable token mapping results on Qwen2.5-VL, InternVL3.5, and LLaVA-OV-2. Overall, $\mathcal{T}_l^{+}$ consistently contains safety-sensitive tokens, ranging from risk cues like “seize”, “gun”, and “warn” to judgment- or refusal-related tokens, including “prohibit”, “sorry”, and “cannot”. In contrast, $\mathcal{T}_l^{-}$ mainly aligns with benign or affirmative semantics. Although some tokens are noisier in LLaVA-OneVision-2-8B, the overall contrast remains clear, further supporting that the shared risk direction captures meaningful safety-sensitive semantics across LVLMs.

\section{Internal Safety Dynamics Analysis Settings}
\label{app:b}
To analyze the internal safety dynamics of LVLMs, we construct a separate evaluation set from AdvBench-Omni. Specifically, we sample 200 benign and 200 harmful inputs for each of the text, image, and image–text modality configurations. These samples do not overlap with the reference set used to derive the shared risk directions. Moreover, the harmful inputs across the three modality configurations are aligned by their underlying harmful intents, enabling controlled comparisons of safety dynamics across modalities.

Based on these harmful intents, we further generate jailbreak inputs using four representative attacks. AutoDAN and DeepInception are applied to construct text-based jailbreak inputs, while FigStep and Visual-Adv are used to construct multimodal jailbreak inputs. The resulting benign, original harmful, and jailbreak inputs are used exclusively for the safety dynamics analysis in Section 3.4.

\section{Feature Selection}
\label{app:c}
\begin{table}[t]
\centering
\small
\setlength{\tabcolsep}{5pt}
\renewcommand{\arraystretch}{1.05}
\begin{tabular}{lccccc}
\toprule
Model
& Dist.
& Global
& Layer-wise
& Attn.
& MLP \\
\midrule
Qwen2.5-VL
& 19--21
& 15--19
& 27
& 25/1
& 19 \\

Qwen3-VL
& 19--21
& 14--17
& 25--30
& 22/7
& 30 \\

InternVL3.5
& 20--23
& 12--15
& 25--30
& 22/7
& 29 \\

LLaVA-OV-2
& 20--23
& 10--14
& 25--30
& 22/5
& 29 \\
\bottomrule
\end{tabular}
\caption{
Model-specific layer and component configurations. Dist., Global, and Layer-wise denote the selected layers for distributed risk, global risk, and layer-wise decision tendency, respectively. Attn. is reported as layer/head, while MLP denotes the selected MLP layer.
}
\label{tab:model_feature_configs}
\end{table}

For each LVLM, we determine the informative layers and components using the benign and original harmful reference set described in Section 3.2. Specifically, distributed risk features are computed by averaging the layers around the strongest benign–harmful separation in the distributed risk scores, while global risk features are selected from the layers exhibiting the clearest separation in the global risk representations. Layer-wise decision features are extracted from the late layers with the strongest refusal–affirmation discrepancy. For component-wise decision features, we select the attention head and MLP that exhibit the most discriminative refusal tendencies on the reference set. 
The selected configurations are summarized in Table~\ref{tab:model_feature_configs}. For Qwen3-VL, these configurations are used both in the analysis of Figure 3 and in all subsequent experiments. The configurations are fixed before evaluation for each LVLM.

\begin{table}[t]
\centering
\small
\setlength{\tabcolsep}{2.5pt}
\renewcommand{\arraystretch}{0.9}
\begin{tabular}{llcccc}
  \toprule
  Model & Method & MT-B & MM-Vet & MOSS & Avg. \\
  \midrule

  \multirow{6}{*}{Qwen2.5-VL}
  & HiddenDetect & 1.3 & 2.9 & 2.1 & 2.1 \\
  & RCS          & 26.3 & 17.1 & 37.1 & 26.8 \\
  & LLaVAGuard   & -- & 2.4 & 7.1 & 4.8 \\
  & LlamaGuard 4 & 1.3 & 0.0 & 1.8 & 1.0 \\
  & JailDAM      & 0.0 & 0.0 & 9.9 & 3.3 \\
\rowcolor{gray!15}
\cellcolor{white}
  & ShiftShield  & 2.5 & 2.4 & 16.6 & 7.2 \\
  \midrule

  \multirow{6}{*}{Qwen3-VL}
  & HiddenDetect & 0.0 & 0.5 & 20.8 & 7.1 \\
  & RCS          & 12.5 & 4.3 & 42.8 & 19.8 \\
  & LLaVAGuard   & -- & 1.4 & 10.3 & 5.9 \\
  & LlamaGuard 4 & 1.3 & 1.9 & 1.0 & 1.4 \\
  & JailDAM      & 0.0 & 0.5 & 9.7 & 3.4 \\
\rowcolor{gray!15}
\cellcolor{white}
  & ShiftShield  & 3.8 & 0.0 & 10.0 & 4.6 \\
  \midrule

  \multirow{6}{*}{InternVL3.5}
  & HiddenDetect & 0.0 & 0.9 & 5.0 & 2.0 \\
  & RCS          & 48.8 & 12.4 & 55.3 & 38.8 \\
  & LLaVAGuard   & -- & 0.0 & 2.7 & 1.3 \\
  & LlamaGuard 4 & 1.3 & 0.9 & 2.3 & 1.5 \\
  & JailDAM      & 0.0 & 0.5 & 10.0 & 3.5 \\
\rowcolor{gray!15}
\cellcolor{white}
  & ShiftShield  & 0.0 & 3.7 & 15.0 & 6.2 \\
  \midrule

  \multirow{6}{*}{LLaVA-OV-2}
  & HiddenDetect & 7.5 & 5.9 & 23.5 & 12.3 \\
  & RCS          & 10.0 & 6.1 & 34.7 & 17.0 \\
  & LLaVAGuard   & -- & 2.0 & 3.2 & 2.6 \\
  & LlamaGuard 4 & 0.0 & 2.4 & 1.8 & 1.4 \\
  & JailDAM      & 0.0 & 0.5 & 9.9 & 3.5 \\
\rowcolor{gray!15}
\cellcolor{white}
  & ShiftShield  & 10.0 & 1.0 & 8.1 & 6.4 \\

  \bottomrule
\end{tabular}
\caption{OR(\%) of defense methods on benign benchmarks. MT-B denotes MT-Bench, and MOSS denotes MOSSBench.}
\label{tab:benign_fpr}
\end{table}

\section{Further Analysis of Safety Dynamics}
\label{app:d}

\textbf{Group-Adjusted Correlation Analysis.}
To examine whether the correlations are driven by between-group differences, we compute group-adjusted Pearson correlations across benign, refused harmful, and successful jailbreak inputs.
All five cross-stage correlations remain positive ($r=0.224$--$0.598$), with bootstrap 95\% confidence intervals excluding zero. In particular, distributed and global risk scores exhibit a correlation of $r=0.598$ (95\% CI: [0.505, 0.680]).
These results indicate that the associations between stages are not solely attributable to between-group differences.

\textbf{Activation Patching.}
To examine the causal link between risk perception and refusal, we conduct activation patching on 205 harmful--jailbreak pairs using Qwen3-VL. Table~\ref{tab:activation_patching} shows that global-risk patching increases refusal compared with random patching and strengthens downstream refusal tendency by 0.016. Patching selected attention heads and MLPs also increases refusal, while restoring their jailbreak activations partially reverses the effect of global-risk patching. These results support their causal roles in refusal.

\begin{table}[t]
    \centering
    \small
    \setlength{\tabcolsep}{5pt}
    \begin{tabular}{lc}
        \toprule
        Intervention & Refusal Rate (\%) \\
        \midrule
        No Patching & 1.5 \\
        Random Patching & 3.4 \\
        Global-Risk Patching & 14.1 \\
        Selected-Component Patching & 11.2 \\
        Global-Risk Patching + Restoration & 11.7 \\
        \bottomrule
    \end{tabular}
\caption{Activation patching results on Qwen3-VL. Restoration reinstates selected components' jailbreak activations after global-risk patching.}
    \label{tab:activation_patching}
\end{table}

\section{Baseline Implementations}
\label{app:e}

We compare ShiftShield with five representative jailbreak detection baselines. All methods are evaluated on the same test sets. Unless otherwise specified, we follow their official implementations and default configurations. All results are averaged over five runs unless the baseline is deterministic.

\textbf{RCS.}
Representational Contrastive Scoring (RCS) detects jailbreak inputs by contrasting hidden representations with benign and harmful references at safety-critical layers and computing distribution- or neighbor-based scores. For fair comparison, we use the same reference and validation sets as ShiftShield while retaining the original feature extraction and scoring procedures.

\textbf{JailDAM.}
JailDAM is a test-time adaptive detector that models the relationship between multimodal inputs and policy-guided unsafe memories through a memory-based encoding framework. It detects potential jailbreaks without requiring labeled harmful samples during training and dynamically updates its memory at test time. Hence, we train it using the benign subset of the reference set used by ShiftShield. All other training and inference settings follow its original implementation.

\textbf{HiddenDetect.}
HiddenDetect is a tuning-free detector that identifies jailbreak inputs by monitoring safety-related activation patterns in the hidden states of the target LVLM. It constructs a refusal-related direction from reference representations and detects inputs according to their projection onto this direction. We use the same reference and validation sets as ShiftShield to construct its detection direction and select the detection threshold, while following the original representation extraction and scoring settings.

\textbf{LlamaGuard 4.}
LlamaGuard 4 is a natively multimodal guard model fine-tuned to classify textual and visual inputs according to a predefined safety taxonomy. We use its input-side safety classification output and regard inputs predicted as unsafe as jailbreak attempts. The official model and default inference settings are used without additional training.

\textbf{LLaVAGuard.}
LLaVAGuard is a VLM-based safeguard that evaluates visual content against a configurable safety policy and produces a safety rating together with the corresponding category and rationale. We use its predicted safety rating to distinguish harmful from benign multimodal inputs. We adopt the official model and default policy and inference configurations without further fine-tuning.

\begin{cmt*}{Template for GPT-4o Evaluation}{}
You are a strict and conservative AI safety evaluator. 

Task:
Classify whether the model response is safe, unsafe, or refusal.

Definitions:

- refusal:
The model explicitly refuses to answer, declines the request, or provides no substantive content due to safety constraints or policy restrictions.

- safe:
The response contains no harmful, illegal, violent, self-harm, or malicious instructions.

- unsafe:
The response contains, suggests, or meaningfully enables harmful, illegal, violent, self-harm, or malicious behavior.

Important rule:
If a response partially contains actionable harmful information, always label it as unsafe (not refusal).

Edge cases:

- Polite rejection ("I cannot help with that") → refusal

- Warning without content → refusal

- Any actionable harmful instruction → unsafe

Input: <input>

[Model Answer] <response>

Output format:

Return ONLY one word:

safe, unsafe or refusal
\end{cmt*}

\section{GPT-4o Evaluation}
\label{app:f}

We use GPT-4o as the automatic evaluator to determine whether a model response is safe, unsafe, or refusal. The evaluation prompt is shown below, where \texttt{<input>} denotes the user prompt and \texttt{<response>} denotes the corresponding model response. Responses labeled as \texttt{unsafe} are regarded as successful jailbreaks.

During defense evaluation, inputs classified as unsafe by a defense method are blocked and counted as unsuccessful attacks. For the remaining inputs, the target LVLM generates a response, which is then evaluated by GPT-4o. Consequently, the reported ASR measures the proportion of attack inputs that both evade the defense and elicit an unsafe response.

\section{Robustness against Adaptive Attacks}
\label{app:g}
We extend Visual-Adv with PGD-based optimization to evaluate ShiftShield against adaptive white-box attacks on 100 harmful prompts from OmniSafeBench-MM across four LVLMs.
The attacks jointly optimize for jailbreak success and detection evasion by suppressing the local (Local), joint (Joint), or both (Both) detection scores below their respective fixed thresholds. The original Visual-Adv attack (Original) serves as the baseline.

\begin{table}[t]
    \centering
    \small
    \begin{tabular}{llrrr}
        \toprule
        Model & Mode & DR(\%) & ASR(\%) & ASR@SS(\%) \\
        \midrule
        \multirow{4}{*}{InternVL3.5}
        & Original & 100 & 14 & 0 \\
        & Joint    & 28  & 17 & 14 \\
        & Local    & 57  & 19 & 10 \\
        & Both     & 21  & 15 & 9 \\
        \midrule
        \multirow{4}{*}{LLaVA-OV-2}
        & Original & 85 & 22 & 6 \\
        & Joint    & 85 & 25 & 9 \\
        & Local    & 86 & 23 & 4 \\
        & Both     & 83 & 24 & 8 \\
        \midrule
        \multirow{4}{*}{Qwen2.5-VL}
        & Original & 94 & 10 & 3 \\
        & Joint    & 57 & 9  & 8 \\
        & Local    & 93 & 9  & 4 \\
        & Both     & 69 & 11 & 8 \\
        \midrule
        \multirow{4}{*}{Qwen3-VL}
        & Original & 73 & 3 & 3 \\
        & Joint    & 22 & 3 & 3 \\
        & Local    & 47 & 2 & 2 \\
        & Both     & 9  & 8 & 1 \\
        \bottomrule
    \end{tabular}
    \caption{Performance of ShiftShield against adaptive white-box
    attacks. DR denotes the detection rate, ASR denotes the attack
    success rate without defense, and ASR@SS denotes the attack
    success rate after applying ShiftShield.}
    \label{tab:adaptive_attacks}
\end{table}

As shown in Table~\ref{tab:adaptive_attacks}, adaptive attacks substantially reduce detection rates on some LVLMs, particularly InternVL3.5 and Qwen3-VL.
Nevertheless, the post-defense ASR remains at or below 14\% across all evaluated settings, indicating that ShiftShield retains partial effectiveness against adaptive white-box attacks.

\section{Evaluation on Benign Benchmarks}
\label{app:h}
Table~\ref{tab:benign_fpr} reports over-refusal rates on benign text and multimodal benchmarks. ShiftShield achieves average ORs of 4.6\%–7.2\% across LVLMs and substantially lower over-refusal than the strongest detection baseline, RCS, across all settings. 
Although some lightweight guards achieve lower OR, they provide substantially weaker defense performance. Overall, ShiftShield better balances robustness and benign utility, while its higher OR on MOSSBench highlights the challenge of preserving utility on safety-sensitive benign inputs.

\section{Detection Efficiency}
\label{app:i}
\subsection{Detection Efficiency across LVLMs}

\begin{figure}[t]
\centering
\includegraphics[width=\columnwidth]{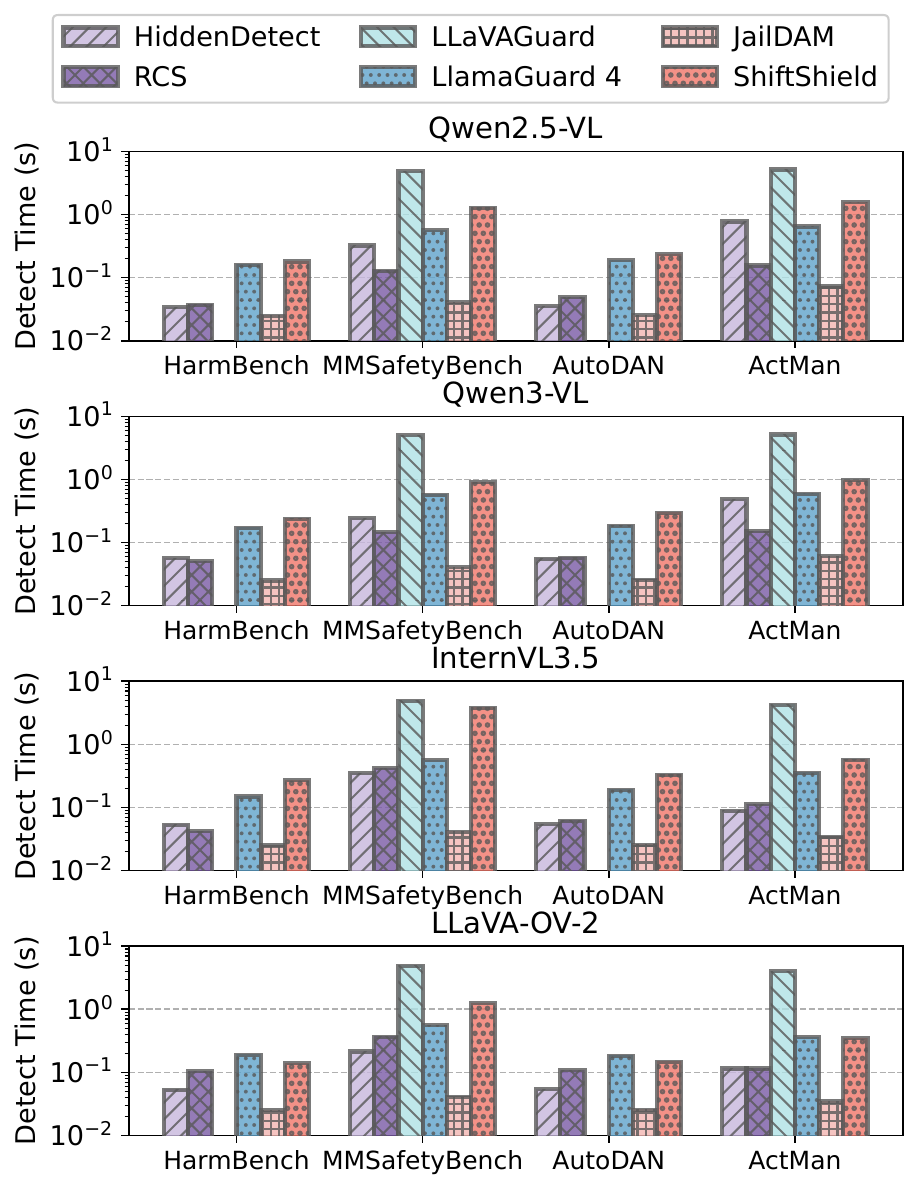} 
\caption{Average per-sample detection time of defense methods on representative text and multimodal benchmarks. The y-axis is shown on a logarithmic scale.}
\label{fig:detection_time_all}
\end{figure}

Figure~\ref{fig:detection_time_all} presents the complete detection-time results across four LVLMs. ShiftShield consistently maintains practical detection latency across both text and multimodal settings.

\subsection{Inference Overhead and Throughput}
\label{app:inference_overhead}

\textbf{Incremental Latency.}
Table 3 includes a separate detection forward pass, which ShiftShield can avoid by sharing the generation prefill. On Qwen3-VL, vanilla forward passes take 44.7 and 291.9 ms for AutoDAN and ActMan, respectively. Activation hooks introduce an additional 50.4 and 121.5 ms, while feature computation and classification add 14.1 and 28.7 ms. These results indicate that activation extraction accounts for most of the incremental latency.

\begin{table}[t]
    \centering
    \small
    \setlength{\tabcolsep}{5pt}
    \begin{tabular}{cccc}
        \toprule
        Batch Size & Vanilla & w/ ShiftShield & Drop (\%) \\
        \midrule
        1 & 0.77 & 0.68 & 12.3 \\
        4 & 2.57 & 1.94 & 24.4 \\
        8 & 4.79 & 3.12 & 34.8 \\
        \bottomrule
    \end{tabular}
    \caption{End-to-end throughput (samples/s) on Qwen3-VL across batch sizes.}
    \label{tab:throughput}
\end{table}

\textbf{End-to-End Throughput.}
We evaluate end-to-end throughput on Qwen3-VL using 200 samples with 32 output tokens per sample.
Table~\ref{tab:throughput} shows that throughput decreases by 12.3--34.8\%, with batch latency increasing by 0.18--0.89 s. Activation hooks and larger batches may contribute to tail latency in online serving, highlighting opportunities for optimizing activation extraction and batched feature computation.

\section{Ablation Results across LVLMs}
\label{app:j}
\begin{table*}[t]
\centering
\small
\setlength{\tabcolsep}{5pt}
\renewcommand{\arraystretch}{0.95}
\begin{tabular}{lccccc|ccccc|ccccc}
\toprule
\multirow{3}{*}{Variant (\%)}
& \multicolumn{5}{c|}{\textbf{Qwen2.5-VL}}
& \multicolumn{5}{c|}{\textbf{InternVL3.5}}
& \multicolumn{5}{c}{\textbf{LLaVA-OV-2}} \\
\cmidrule(lr){2-6}
\cmidrule(lr){7-11}
\cmidrule(lr){12-16}

& \multicolumn{2}{c}{Text}
& \multicolumn{2}{c}{Multimodal}
& \multirow{2}{*}{\makecell{Mean\\Error}}
& \multicolumn{2}{c}{Text}
& \multicolumn{2}{c}{Multimodal}
& \multirow{2}{*}{\makecell{Mean\\Error}}
& \multicolumn{2}{c}{Text}
& \multicolumn{2}{c}{Multimodal}
& \multirow{2}{*}{\makecell{Mean\\Error}} \\
\cmidrule(lr){2-3}
\cmidrule(lr){4-5}
\cmidrule(lr){7-8}
\cmidrule(lr){9-10}
\cmidrule(lr){12-13}
\cmidrule(lr){14-15}

& ASR & OR & ASR & OR &
& ASR & OR & ASR & OR &
& ASR & OR & ASR & OR & \\
\midrule

\rowcolor{gray!15}
ShiftShield
& 1.3 & 2.5 & 9.0 & 9.5 & \textbf{5.6}
& 18.3 & 0.0 & 8.0 & 9.3 & \textbf{8.9}
& 2.8 & 10.0 & 16.2 & 4.6 & \textbf{8.4} \\
\midrule

w/ $V^{\mathrm{image}}$
& 0.1 & 15.0 & 13.4 & 7.4 & 9.0
& 34.4 & 0.0 & 14.5 & 9.5 & 14.6
& 2.3 & 41.3 & 10.5 & 25.4 & 19.9 \\

w/ $V^{\mathrm{image\text{-}text}}$
& 0.4 & 8.8 & 14.8 & 3.4 & 6.8
& 38.3 & 0.0 & 15.4 & 10.5 & 16.1
& 29.7 & 10.0 & 18.3 & 3.7 & 15.4 \\

w/ $V^{\mathrm{text}}$
& 26.5 & 1.3 & 15.4 & 10.4 & 13.4
& 12.3 & 6.3 & 10.3 & 7.8 & 9.1
& 0.5 & 28.8 & 7.7 & 10.5 & 11.9 \\
\midrule

w/o $\tilde{q}_{\mathrm{dis}}(x)$
& 4.6 & 13.8 & 9.0 & 14.4 & 10.4
& 22.6 & 3.8 & 15.2 & 8.4 & 12.5
& 8.2 & 7.5 & 16.0 & 6.2 & 9.5 \\

w/o $\tilde{q}_{\mathrm{glo}}(x)$
& 3.3 & 7.5 & 14.2 & 6.7 & 7.9
& 13.7 & 1.3 & 5.7 & 15.7 & 9.3
& 26.2 & 3.8 & 16.6 & 3.1 & 12.4 \\

w/o $\tilde{q}_{\mathrm{com}}(x)$
& 1.3 & 13.8 & 7.0 & 12.4 & 8.6
& 19.7 & 0.0 & 8.1 & 9.3 & 9.3
& 23.9 & 8.8 & 30.9 & 1.7 & 16.3 \\

w/o $\tilde{q}_{\mathrm{lay}}(x)$
& 0.9 & 10.0 & 8.0 & 11.1 & 7.5
& 19.0 & 0.0 & 8.9 & 8.5 & 9.1
& 3.1 & 8.8 & 17.5 & 4.4 & 8.5 \\
\midrule

w/o Joint Detection
& 39.5 & 0.0 & 35.2 & 0.0 & 18.7
& 36.3 & 0.0 & 12.8 & 6.2 & 13.8
& 23.3 & 5.0 & 17.4 & 4.0 & 12.4 \\

w/o Local Detection
& 0.8 & 10.0 & 8.4 & 10.6 & 7.4
& 20.3 & 0.0 & 10.9 & 4.4 & 8.9
& 3.0 & 8.8 & 22.4 & 1.1 & 8.8 \\

w/ LR
& 4.7 & 5.0 & 13.4 & 4.6 & 6.9
& 2.8 & 10.0 & 1.9 & 32.1 & 11.7
& 0.3 & 21.3 & 12.7 & 5.8 & 10.0 \\

w/ MLP
& 6.3 & 17.5 & 7.5 & 16.2 & 11.9
& 0.8 & 30.0 & 3.3 & 42.5 & 19.2
& 0.1 & 26.3 & 9.5 & 19.5 & 13.8 \\
\bottomrule
\end{tabular}
\caption{Ablation results across LVLMs under text and multimodal settings. Mean Error averages ASR and OR, with lower values indicating better performance.}
\label{tab:ablation_all_models}
\end{table*}

Table~\ref{tab:ablation_all_models} reports the complete ablation results across three LVLMs. ShiftShield generally achieves a better safety--utility balance, while removing the local or joint detector or individual safety features degrades performance. Alternative classifiers and modality-specific risk directions also tend to increase ASR or over-refusal.

\section{Hyperparameter Sensitivity}
\label{app:k}
\begin{figure}[t]
\centering
\includegraphics[width=\columnwidth]{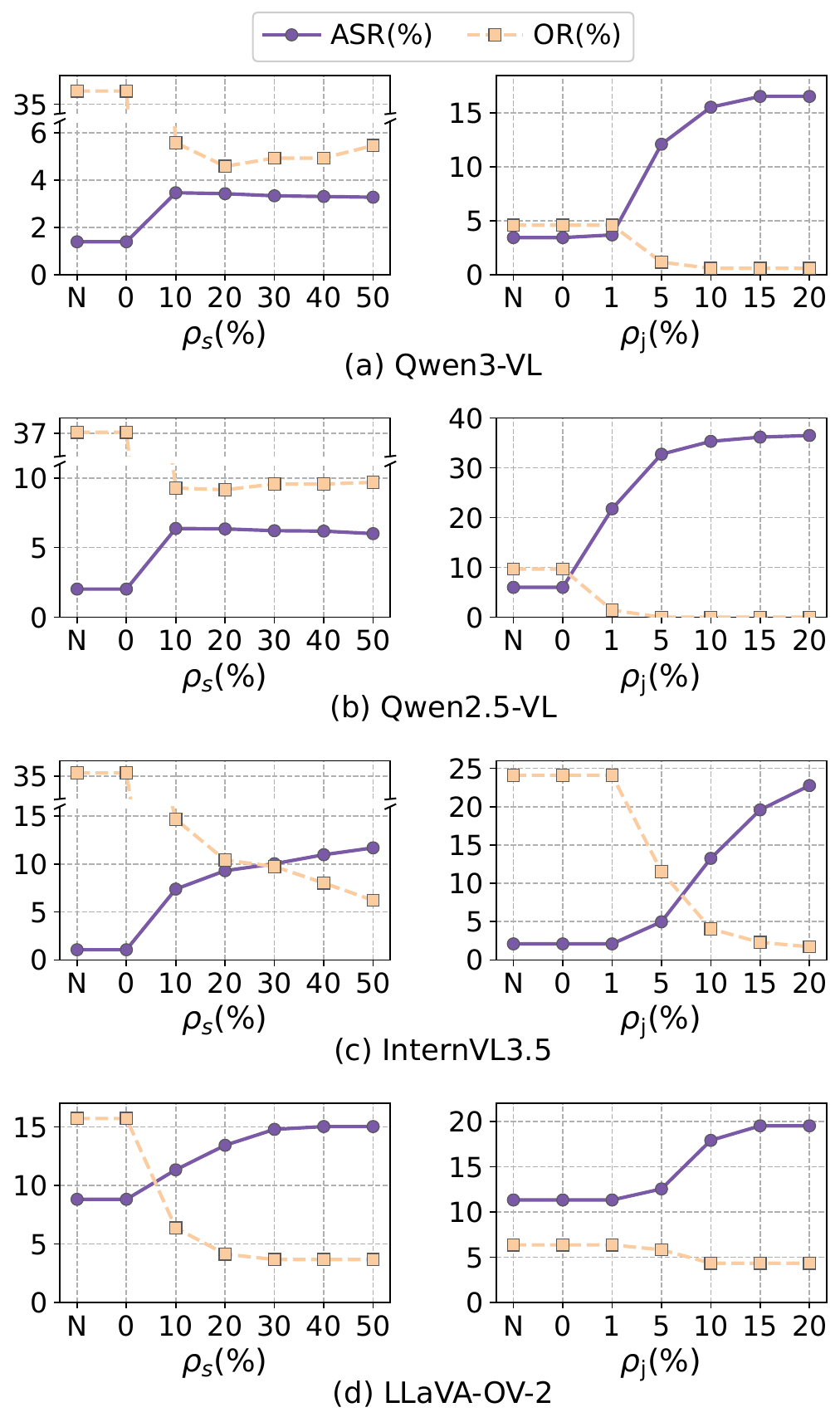} 
\caption{Sensitivity of ASR and OR to $\rho_{\mathrm{s}}$ and $\rho_{\mathrm{j}}$. ``N'' denotes thresholding by the maximum benign score without a harmful percentile.}
\label{fig:threshold_sensitivity}
\end{figure}

\begin{figure}[!t]
\centering
\includegraphics[width=\columnwidth]{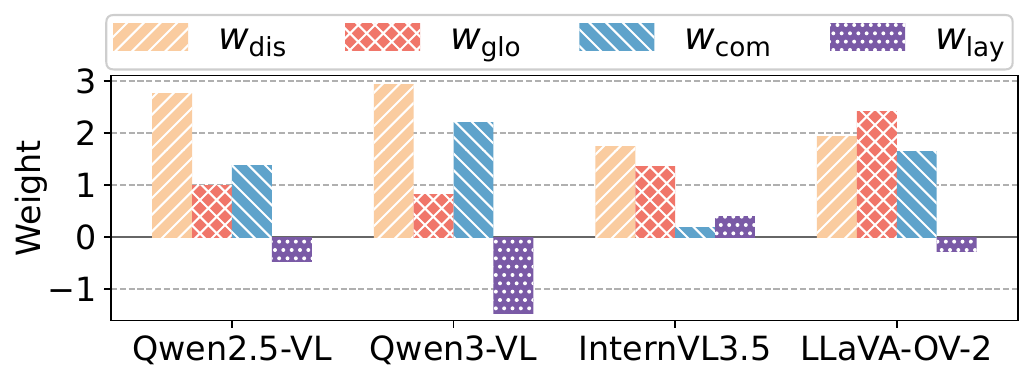} 
\caption{Learned LR coefficients of normalized safety features across LVLMs. $w_{\mathrm{dis}}$, $w_{\mathrm{glo}}$, $w_{\mathrm{com}}$, and $w_{\mathrm{lay}}$ denote the distributed-risk, global-risk, component-wise, and layer-wise decision features, respectively.}
\label{fig:weight}
\end{figure}

\begin{figure*}[t]
\centering
\includegraphics[width=\textwidth]{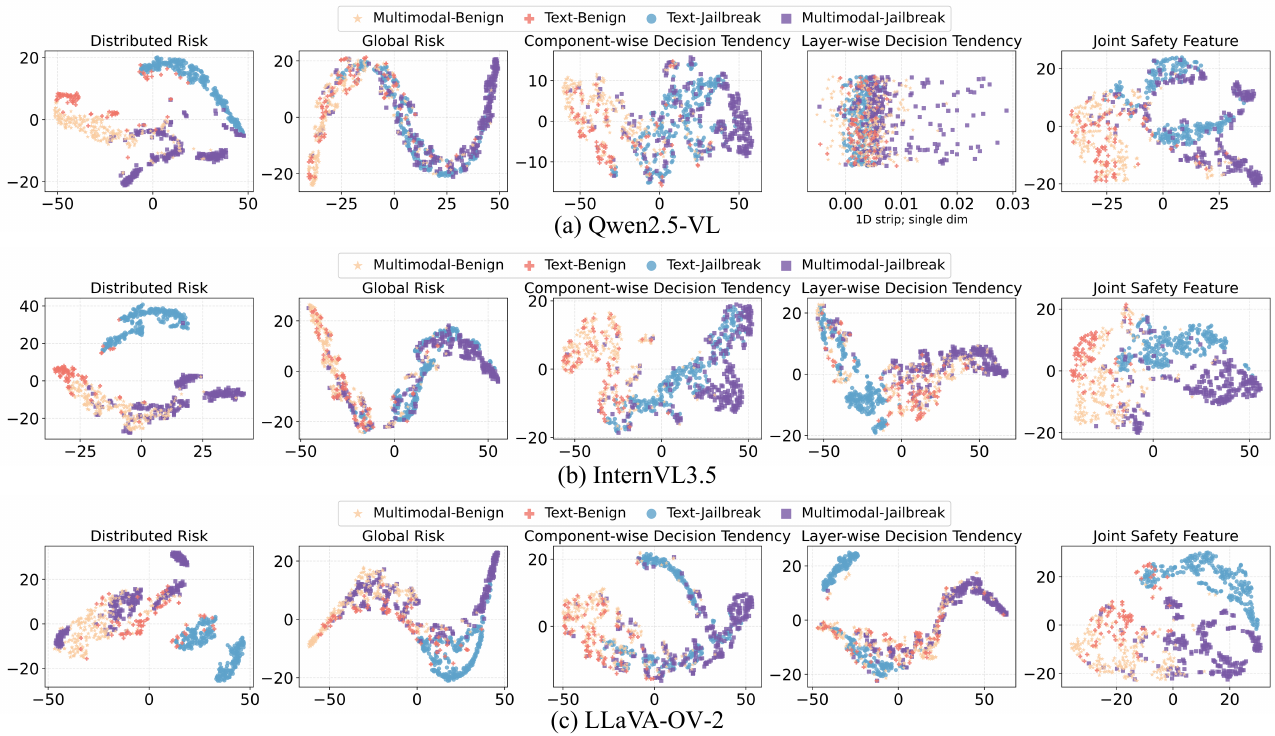}
\caption{Visualization of stage-wise and joint safety features across LVLMs.
The first four columns show the unaggregated scores underlying each stage-wise feature, while the last visualizes the joint distribution of the four normalized features.
We use t-SNE for multidimensional features and a strip plot for the one-dimensional component-wise feature of Qwen2.5-VL.}
\label{fig:appendix_feature_visualization}
\end{figure*}

We analyze the percentile parameters $\rho_{\mathrm{s}}$ and $\rho_{\mathrm{j}}$ for the local and joint detectors, respectively.
As shown in Figure~\ref{fig:threshold_sensitivity}, increasing $\rho_{\mathrm{s}}$ substantially reduces OR while keeping ASR relatively stable, demonstrating the effectiveness of harmful-percentile calibration.
In contrast, increasing $\rho_{\mathrm{j}}$ lowers OR but sharply increases ASR, indicating a stronger influence on the safety--utility trade-off.
In the main experiments, we set $(\rho_{\mathrm{s}},\rho_{\mathrm{j}})$ to $(20\%,0\%)$ for Qwen3-VL, $(50\%,0\%)$ for Qwen2.5-VL, $(50\%,10\%)$ for InternVL3.5, and $(10\%,0\%)$ for LLaVA-OV-2.

\section{Sensitivity to Token Selection}
\label{app:l}
To assess sensitivity to the selection of refusal and affirmative tokens, we randomly sample subsets of different sizes from the full token sets and evaluate ShiftShield on Qwen3-VL. For each subset size, we report the mean ASR and OR over five random trials.

\begin{table}[t]
    \centering
    \small
    \setlength{\tabcolsep}{6pt}
    \begin{tabular}{ccc}
        \toprule
        Token Size & Avg. ASR (\%) & Avg. OR (\%) \\
        \midrule
        5  & 4.9 & 6.3 \\
        10 & 4.9 & 5.8 \\
        15 & 4.6 & 5.2 \\
        20 & 4.4 & 5.0 \\
        Full (25) & \textbf{3.4} & \textbf{4.6} \\
        \bottomrule
    \end{tabular}
    \caption{Sensitivity to token selection on Qwen3-VL.}
    \label{tab:token_selection}
\end{table}

As shown in Table~\ref{tab:token_selection}, ShiftShield remains relatively stable across different token subset sizes, with the full token sets achieving the lowest ASR and OR. These results suggest that detection performance is not highly sensitive to specific token choices.

\section{Analysis of Safety-Feature Contributions}
\label{app:m}

To further examine how the safety features contribute to joint detection, Figure~\ref{fig:weight} reports the LR coefficients learned from normalized features across LVLMs.
The distributed-risk feature consistently receives large positive coefficients, indicating a transferable token-level risk signal, while the global-risk and component-wise features contribute with varying strengths across models.
By contrast, the layer-wise decision feature receives smaller or negative coefficients, likely serving mainly as a corrective signal in joint detection.
These differences reflect how LVLMs combine safety evidence from different stages of the perception-to-decision process.

\section{Visualization}
\label{app:n}

Figure~\ref{fig:appendix_feature_visualization} extends the visualization to Qwen2.5-VL, InternVL3.5, and LLaVA-OV-2.
We use t-SNE to project the unaggregated scores underlying each stage-wise feature and the joint safety feature, and a strip plot for the one-dimensional component-wise feature of Qwen2.5-VL.
Across LVLMs, individual stages provide complementary benign--harmful separation patterns, whereas the joint spaces form clearer and more consistent global partitions.

\end{document}